\documentclass[lettersize,journal]{IEEEtran}
\PassOptionsToPackage{table}{xcolor}
\usepackage{amsmath,amsfonts}
\usepackage{algorithmic}
\usepackage{algorithm}
\usepackage{array}
\usepackage[caption=false,font=normalsize,labelfont=sf,textfont=sf]{subfig}
\usepackage{textcomp}
\usepackage{stfloats}
\usepackage{url}
\usepackage{verbatim}
\usepackage{graphicx}
\usepackage{cite}
\usepackage{times}
\usepackage{latexsym}

\usepackage[T1]{fontenc}

\usepackage[utf8]{inputenc}

\usepackage{microtype}

\usepackage{inconsolata}

\usepackage[utf8]{inputenc} 
\usepackage[T1]{fontenc}    
\usepackage{hyperref}       
\usepackage{url}            
\usepackage{booktabs}       
\usepackage{amsfonts}       
\usepackage{nicefrac}       
\usepackage{microtype}      
\usepackage[normalem]{ulem}
\usepackage{graphicx}
\usepackage{listings}
\usepackage{xcolor}

\definecolor{headerblue}{RGB}{232,240,248}
\definecolor{headerlavender}{RGB}{237,232,248} 
\definecolor{headergray}{RGB}{238,241,245} 
\definecolor{modelblue}{RGB}{218,232,246}
\definecolor{rowgray}{RGB}{248,248,248}
\definecolor{bestblue}{RGB}{0,80,150}
\definecolor{softyellow}{RGB}{255,242,204}
\definecolor{softpink}{RGB}{248,218,226}
\definecolor{softgreen}{RGB}{220,240,220}
\definecolor{baselinegray}{HTML}{D9D9D9}
\usepackage[most]{tcolorbox}
\usepackage{caption}
\usepackage{enumitem}
\definecolor{skillorange}{RGB}{255, 165, 0} 

\definecolor{promptbackground}{HTML}{F7F7F7}
\definecolor{promptborder}{HTML}{B8B8B8}
\newcommand{\osfrepository}{%
  \href{https://osf.io/py6md/files/osfstorage}{OSF repository}%
}
\lstdefinestyle{systemprompt}{
    basicstyle=\ttfamily\scriptsize,
    backgroundcolor=\color{promptbackground},
    rulecolor=\color{promptborder},
    frame=single,
    framerule=0.5pt,
    framesep=6pt,
    breaklines=true,
    breakatwhitespace=false,
    columns=fullflexible,
    keepspaces=true,
    showstringspaces=false,
    upquote=true,
    xleftmargin=0.5em,
    xrightmargin=0.5em,
    aboveskip=0.8em,
    belowskip=0.8em,
    captionpos=t
}

\begin{document}

\title{$\text{TSA}^2$: Trustworthy Speech AI for Traffic Stop Analysis} 


\author{%
Shih-Heng~Wang\textsuperscript{*},
Tiantian~Feng\textsuperscript{*},
Aditya~Kommineni\textsuperscript{*},
Jackson~Trager,
Sajjad~Shahabi,
Hong~Nguyen,
Chenhao~Wu,
Ameya~Godbole,
Parsa~Hejabi,
Kerby~Bennett,
Georgios~Chochlakis,
Nick~Weller,
Benjamin~A.~T.~Graham,
Morteza~Dehghani,
and~Shrikanth~Narayanan%

\thanks{Shih-Heng Wang, Tiantian Feng, Aditya Kommineni,
Jackson Trager, Sajjad Shahabi, Hong Nguyen, Chenhao Wu,
Ameya Godbole, Parsa Hejabi, Chenhao Wu,
Benjamin A. T. Graham, Morteza Dehghani, and
Shrikanth Narayanan are affiliated with the University of
Southern California, Los Angeles, CA, USA.}%
\thanks{Kerby Bennett is affiliated with the University
of California, Los Angeles, Los Angeles, CA, USA.}%
\thanks{Nick Weller is affiliated with the University of
California, Riverside, Riverside, CA, USA.}%
}

\markboth{Journal of \LaTeX\ Class Files,~Vol.~14, No.~8, August~2021}%
{Shell \MakeLowercase{\textit{et al.}}: A Sample Article Using IEEEtran.cls for IEEE Journals}


\maketitle

\begin{abstract}
Body-worn cameras (BWCs) document large volumes of police–civilian interactions, yet access restrictions and labor-intensive review limit their use for systematic traffic-stop analysis. We introduce Trustworthy Speech AI for Traffic Stop Analysis (TSA²), a large-scale speech-based analysis of real-world traffic stops comprising data annotation, pipeline development, and empirical evaluation. We annotate more than 1,000 traffic-stop BWC recordings from the Los Angeles Police Department using standardized and quality-assurance workflow. Using these annotations, we develop a cascaded pipeline combining foreground/background speaker diarization, automatic speech recognition, and large language model (LLM)-based event identification to locate officer speech, transcribe its content, and identify key procedural events. We evaluate individual components and the full pipeline under varying levels of human annotation and automation to examine how upstream errors affect downstream event identification. Across five event categories, the fully automatic pipeline achieves a macro-F1 of 0.749, compared with 0.745 when the same LLM uses human-annotated inputs. These results indicate that automated speech-processing outputs preserve sufficient semantic information for event identification, supporting scalable analysis of real-world traffic-stop recordings.
\end{abstract}


\section{Introduction}

\begin{figure*}[h]
    \centering
    \includegraphics[width=\textwidth]{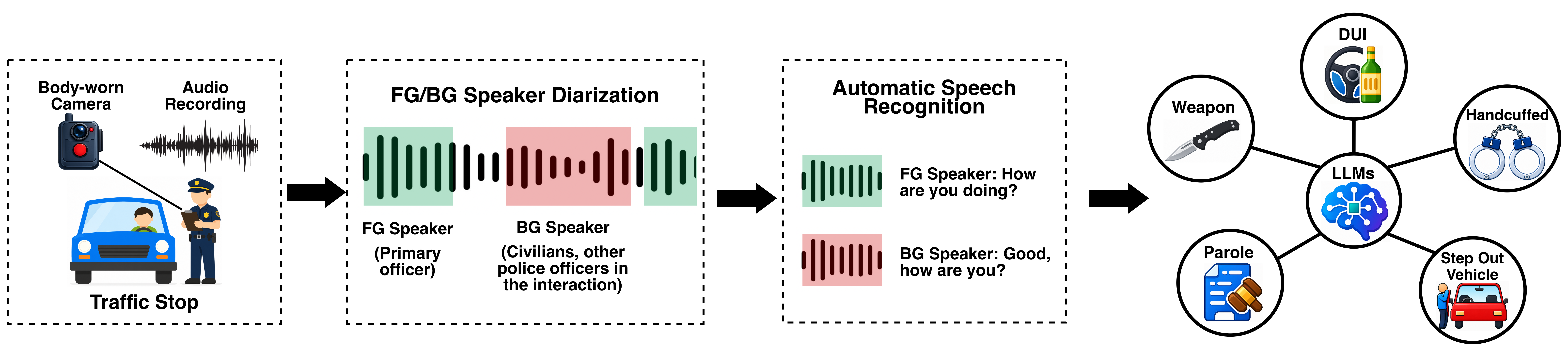}
    \caption{Overview of $\text{TSA}^2$: FG/BG speaker diarization identifies officer speech in BWCs recordings, ASR transcribes it, and an LLM identifies key procedural events.}
    \label{fig:pipeline}
    \vspace{-3mm}
\end{figure*}

Traffic stops are among the most common interactions between police officers and civilians in the United States, yet they often lead to stressful encounters with adverse consequences for both. To promote transparency and accountability, police departments have increasingly adopted body-worn cameras (BWCs)~\cite{mccluskey2023video, bwc1, bwc2, bwc3, bwc4, voigt2017language,camp2021thin}, generating large volumes of recordings that document these interactions. However, the sensitive nature of traffic-stop footage restricts access, while the scale of the data makes comprehensive internal human review impractical. As a result, much of this footage remains underutilized, limiting its potential to support everyday transparency and accountability.

To address this challenge, we aim to support large-scale traffic-stop analysis using modern speech technologies. \textbf{Speech} is the primary means of communication between officers and civilians during traffic stops and provides evidence relevant to evaluating procedural compliance and officer–civilian communication. For example, procedurally important events, such as inquiries about alcohol or drug use in the context of DUI investigations, are often reflected in spoken dialogue. However, reviewing evidence related to these events requires locating relevant segments within lengthy recordings—a time-consuming task that limits the scale of human review. Automated speech analysis can help reviewers locate these segments more efficiently, enabling large-scale review of traffic-stop interactions and supporting accountability.

Prior work has explored speech-based analysis of traffic stops and BWC footage. For example, \cite{stanford_pipeline} developed a speech processing pipeline for traffic stops, including data alignment and filtering, officer speech detection, and automatic speech recognition (ASR) fine-tuning under resource constraints. \cite{radio_asr} collected a manually transcribed broadcast police communications corpus and used it to fine-tune and evaluate ASR models. More recently, \cite{stanford_dataset} introduced a pipeline for constructing datasets from publicly released traffic-stop BWC footage and benchmarked ASR models. Together, these studies provide an important foundation for applying speech technology to large-scale traffic-stop analysis.

Among these prior works, \cite{stanford_pipeline} is the most closely related to our goal, as it develops a speech processing pipeline for traffic-stop analysis. However, their analysis primarily focuses on speech-processing outputs, without further connection to real-world events that shape people’s everyday experiences during traffic stops. Moreover, due to computational constraints, their work does not evaluate and fully fine-tune the latest and stronger models for either officer speech detection or ASR. As a result, it remains unclear how well current speech technologies can perform in this domain, and whether they support higher-level traffic-stop analysis.

To address these gaps, we introduce $\text{TSA}^2$: \textit{Trustworthy Speech AI for Traffic Stop Analysis}, a large-scale analysis of real-world traffic stops, as illustrated in Fig.~\ref{fig:pipeline}. We first annotated more than 1,000 real-world BWC recordings of traffic stops from the Los Angeles Police Department (LAPD) (Sec~\ref{sec:dataset}). To promote annotation quality and consistency, we implemented a quality-assurance process comprising standardized annotator training, multi-phase annotation process, and annotator-in-the-loop workflow.
Using these annotations, we developed a cascaded speech-based pipeline consisting of foreground/background (FG/BG) speaker diarization (Sec~\ref{subsec:pipeline_sd}), ASR (Sec~\ref{subsec:pipeline_asr}), and large language model (LLM)-based event identification (Sec~\ref{subsec:pipeline_llm}) to analyze these data. The pipeline identifies officer speech segments, transcribes their spoken content, and detects procedurally important events. To the best of our knowledge, this is the first study to investigate LLM-based event identification in traffic-stop BWC recordings using the outputs of a fully automatic speech-processing pipeline.

To assess the pipeline's effectiveness, we first evaluate each component separately, including two classes of FG/BG models (Sec~\ref{subsec:setup_sd}), three classes of ASR models (Sec~\ref{subsec:setup_asr}), and three classes of LLMs (Sec~\ref{subsec:setup_llm}). Next, we evaluate the full pipeline under settings with varying levels of human annotation and automation, allowing us to quantify how errors from speaker diarization and ASR affect downstream event identification.

We report diarization (Sec~\ref{subsec:fgbg_result}) and ASR (Sec~\ref{subsec:asr_result}) error for state-of-the-art open-source models. 
Furthermore, we show that LLM-based event identification using automatic outputs performs comparably to that using human annotations, indicating that the pipeline preserves meaningful information for downstream analysis (Sec~\ref{subsec:llm_result}). Specifically, with the same LLM backbone, the fully automatic setting achieves a macro-F1 of 0.749 across five events, compared with 0.745 for the human-annotation setting.

To provide more insight and connect our work to the real world, first, we move beyond the speech-processing evaluations in previous work~\cite{stanford_pipeline} to investigate why our automatic pipeline performs well on event identification (Sec~\ref{subsec:coverage_analysis}). Next,we qualitatively analyze event-identification failures, distinguishing missing evidence from LLM interpretation errors (Sec~\ref{subsec:event_failures}). Last, we further examine event-conditioned diarization and ASR errors (Sec~\ref{subsec:error_analysis}) and connect ASR error patterns to their practical implications for real-world accountability (Sec~\ref{subsec:error_metric_discussion}).

In summary, our three main contributions are:
\begin{enumerate}
    \item We annotate over 1,000 LAPD traffic-stop BWC recordings through a structured quality-assurance process, supporting model training and evaluation for speech-based traffic-stop analysis.

    \item We develop a cascaded pipeline combining FG/BG speaker diarization, ASR, and LLM-based identification of key procedural events.

    \item We show that event identification using output from the proposed automatic pipeline performs comparably to using human-annotation, demonstrating that our pipeline supports large-scale analysis of real-world traffic stop BWC recordings.
\end{enumerate}

\section{Dataset}
\label{sec:dataset}

We obtained a corpus of real-world traffic-stop BWC recordings from the LAPD. The corpus is part of a broader project aimed at building community-informed AI tools that can automate the analysis of BWC footage and facilitate transparency, accountability, and organizational learning~\cite{graham2026communityinformedaimodelspolice, sierra2026disconnected, muttram_etal2026}. Unlike datasets from prior work~\cite{stanford_pipeline, stanford_dataset}, the broader corpus contains not only speaker identity, speech timestamps, and transcripts, but also additional traffic-stop attributes, including procedurally important events such as investigative questioning or requests for the civilian to step out of the vehicle. 

Previous research using this corpus has primarily analyzed human-annotated transcripts to assess perceptions of respect in traffic-stop interactions~\cite{moladataset}. In the present study, we use the speech and event annotations. Below, we describe the subset of the corpus used in this study.
\vspace{-1mm}
\subsection{Data Collection, Sampling, and Dataset Summary}
\label{subsec:data_collection}

The LAPD provided our research team with access to nearly 2,000 BWC recordings associated with a stratified random sample of approximately 1,000 traffic stops conducted by LAPD officers between September 1, 2021, and August 31, 2022. The sample was stratified by month and balanced such that 50\% of the stops involved a search and 50\% did not.

To further ensure data quality, we excluded incidents that were not valid traffic stops as well as recordings that did not adequately capture the primary officer--civilian interaction (e.g., footage from officers who did not directly interact with the driver). Also, due to resource constraints, not all videos received human correction of diarization and transcription. Note that a single traffic stop may involve recordings from multiple officers, the numbers of stops and videos are not identical.  The final dataset consisted of \textbf{1,005} videos.

We partitioned the dataset into training, development, and test sets containing 675, 143, and 187 videos, corresponding to approximately 150, 20, and 56 hours of footage, respectively. These durations refer to the full recordings rather than only speech segments. To facilitate reliable evaluation of downstream event identification, the test set was manually selected to provide sufficient samples for each of the five target events. All experimental results are reported on this test set.
Table~\ref{tab:test_label_distribution} summarizes the test-set label distribution, and Section~\ref{subsec:corpus_attr} defines the five target events.

\begin{table}[t]
\centering
\caption{Label distribution of the test set. The total includes only samples clearly labeled as \textit{Yes} or \textit{No}.}
\label{tab:test_label_distribution}
\resizebox{\linewidth}{!}{%
\begin{tabular}{l|rrr|c}
\toprule
\rowcolor{headergray}
\textbf{Event} & \textbf{Yes} & \textbf{No} & \textbf{Total} & \textbf{Yes (\%)} \\
\midrule
\rowcolor{rowgray}
Step Out & 103 & 78 & 181 & 56.9 \\
Handcuffed & 91 & 94 & 185 & 49.2 \\
\rowcolor{rowgray}
Parole/Prob. & 92 & 90 & 182 & 50.5 \\
Weapon Inquiry & 86 & 95 & 181 & 47.5 \\
\rowcolor{rowgray}
DUI Inquiry & 57 & 128 & 185 & 30.8 \\
\bottomrule
\end{tabular}%
}
\vspace{-3mm}
\end{table}

Since the dataset and its split were constructed specifically for this work, we considered potential concerns regarding data leakage. First, although recordings from the same traffic stop may appear in different splits, each recording is captured from a different officer's perspective. Consequently, the audio content differs substantially across recordings. Moreover, our pipeline processes officer-centric speech, resulting in independently annotated transcripts for each officer's recording. As a result, recordings from the same traffic stop do not constitute duplicated samples and do not introduce meaningful data leakage.
\vspace{-1mm}
\subsection{Corpus Attributes}
\label{subsec:corpus_attr}

\noindent \textbf{Speech-related annotations.}
For building and evaluating our speech processing pipeline, we use three types of speech-related annotations: speaker identity, speech timestamps, and transcripts for both officer and civilian speech. Given a traffic-stop audio recording, annotators identify all human speech in the recording and label the speaker identity, the start and end time of each speech segment, and the spoken content. The speaker identity and timestamp annotations are used to train and evaluate the FG/BG diarization component, while the transcript are used to train and evaluate the ASR component.

\noindent \textbf{Event categories.}
In addition to the components typically included in speech processing pipelines for traffic-stop analysis, we further perform LLM-based event identification. From the annotations available in the broader corpus, we focus on five event categories that capture concrete officer actions or inquiries during a traffic stop. The definitions of these five events are as follows:
\begin{itemize} 
\item \textbf{Step Out of Vehicle:} Officer directs any civilian to exit the vehicle.
\item \textbf{Handcuffed:} Any civilian is placed in handcuffs.
\item \textbf{Parole/Probation Question:} Officer asks about parole or probation status.
\item \textbf{Weapon Inquiry:} Officer asks whether civilian has a weapon.
\item \textbf{DUI/Drug Inquiry:} Officer asks about alcohol/drug use or possession.
\end{itemize}

We select these events because they correspond to concrete officer actions or questions that can directly shape a civilian’s experience during a traffic stop. They are also primarily determined by officer behavior rather than civilian behavior, making them relatively objective and well aligned with our officer-centered pipeline. Although all five events usually leave contextual evidence in speech, \textit{Handcuffed} is not itself a speech act and is most directly observable in the visual modality. We include this event to assess how effectively a speech-only processing pipeline can detect an inherently multimodal event. 
To ensure consistency between human annotations and model predictions, we provide the same event definitions used during annotation to the LLM in the prompt.

\vspace{-1mm}
\subsection{Annotation Protocol}
\label{subsec:annotation_protocol}

This section summarizes the process of collection and annotation of the data used in this study. Additional details, including the annotation manuals, the Bank of Labels, and annotator training materials, are available in our \osfrepository.

\noindent\textbf{Annotator recruitment and training.}
In total, 44 annotators were recruited and trained. The annotator pool included former law enforcement officers and formerly incarcerated individuals~\cite{moladataset}. Their prior experiences with the criminal legal system provided them with relevant knowledge of law-enforcement interactions and procedures. To incorporate a broad range of perspectives and reduce the potential for systematic bias, we recruited annotators with diverse ages, racial and gender identities, residential backgrounds, and occupations.

Before reviewing LAPD footage, all annotators completed a five-hour training program covering the annotation platform, the full annotation manual, and the Bank of Labels (refer to \osfrepository). The training included supervised practice on publicly available and held-out BWC recordings, as well as resources for recognizing and coping with secondary trauma. To promote consistency between annotators, practice annotations were compared with gold-standard labels created by annotation managers, and disagreements were reviewed to align annotators' interpretations with the guidelines.
For example, during the speaker diarization and transcript annotation phase, annotation managers evaluated each participant's practice annotations and provided individualized feedback, while recurring errors were addressed through general refresher training.

\noindent\textbf{Multi-Phase annotation procedure.}
The annotation process was divided into multiple phases, with each phase focusing on a specific aspect of the recordings. This design reduced the cognitive burden associated with performing several annotation tasks simultaneously and allowed annotators to concentrate on the accuracy of each task.

Before human annotation, we used WhisperX~\cite{whisperx} to generate initial transcripts and speaker diarization outputs for each traffic stop. WhisperX was selected because of its strong performance on egocentric audiovisual data, including its first-place result in the Ego4D transcription challenge~\cite{ego4dchallenge}. Providing automated initial outputs reduced the amount of transcription required from scratch, allowing annotators to focus on verification and correction while improving the efficiency of the large-scale annotation process. To further improve annotation quality and efficiency, we developed custom annotation software~\cite{hejabi2024cvat} that standardized and simplified the annotation workflow. The software can reduce annotators' operational burden and allowed them to focus on producing accurate and consistent annotations.

In the first phase, annotators corrected errors in the automatically generated transcripts and diarization labels. In the subsequent phase, they identified and labeled police officers and civilians appearing in the BWC recordings. The final phase relevant to this study focused on officer--civilian interactions, including key officer actions and encounter outcomes. Note that we describe only the annotation phases relevant to the present work; documentation for the complete annotation process is provided in the repository linked above.

\noindent\textbf{Annotator-in-the-Loop workflow.}
We used an annotator-in-the-loop workflow to maintain annotation quality through continuous monitoring and targeted feedback~\cite{SchmerGalunder2024AnnotatorLoop}. Because the annotation process extended over a long period, annotators' interpretations could gradually drift from the established guidelines. To detect and mitigate such inconsistencies, gold-standard examples were periodically inserted into the annotation workflow, and annotation managers compared the completed annotations against the reference labels. When systematic errors or inconsistencies were identified, annotators received targeted feedback or additional training. This process helped maintain alignment with the annotation guidelines throughout the project.


\section{Pipeline}

Figure~\ref{fig:pipeline} illustrates our proposed pipeline. First, given the audio stream from a BWC recording, we apply FG/BG prediction to estimate speaker activity over time. Next, we use the predicted FG/BG timestamps to segment the audio and apply an ASR model to generate segment-level transcriptions. Last, we use an LLM to analyze the resulting transcripts to identify whether specific procedurally important events occurred during the traffic stop.
\vspace{-1mm}
\subsection{FG/BG Speaker Diarization}
\label{subsec:pipeline_sd}
The first step of our pipeline is to identify speech activity from different speakers. This allows us to determine who spoke and when, which is important for supporting transparency and accountability in police--civilian interactions. Since BWC recordings are egocentric and centered on the officer wearing the camera, we follow the officer-centric formulation of prior work~\cite{stanford_pipeline}, treating the camera-wearing officer as FG and all other speech, including speech from civilian drivers, passengers, and other officers, as BG in a FG/BG speaker diarization task.

This formulation considers the practical limitation of real-world BWC recordings: BG speech frequently contains multiple non-camera-wearing speakers, making it difficult to reliably distinguish individual speakers within the BG channel. As a result, BG speech can be challenging to diarize or transcribe, even for human annotators. Therefore, to ensure the validity of our analysis, we make our pipeline officer-centric, for which annotations can be made with stronger human consensus.

Similar to the standard diarization system, the FG/BG model predicts a frame-level speaker labels from FG/BG and silence or noises. This will be converted to all time intervals containing FG and BG speech from the camera-wearing officer within each traffic stop, represented as a sequence of start and end timestamps, such as FG: $\left[(10.0,21.1),\ (25.6,28.7),\ (32.3,37.9),\ \ldots\right]$ and BG: $\left[(22.0,24.2),\ (30.1,35.2),\ \ldots\right]$. These timestamps are then used to extract the corresponding segments from the full-length audio, which are passed to the ASR module for transcription.


\vspace{-1mm}
\subsection{ASR}
\label{subsec:pipeline_asr}
Given the speech segments produced by the FG/BG model, we perform ASR to transcribe the spoken content. This step converts officer-centric speech into structured text, supporting transparency and accountability in traffic-stop analysis. In addition, it provides the textual input needed for large-scale LLM-based event identification.

A key challenge in this setting is that traffic-stop recordings are collected in noisy outdoor environments, where traffic noise, environmental sounds, and microphone limitations can substantially degrade audio quality. The received signal may also become unstable when officers engage in physical movements or other actions during the stop.

Given these domain-specific challenges, it remains unclear whether existing ASR systems can generalize effectively to real-world egocentric audio. Accurate transcripts are essential for preserving spoken information and increasing the likelihood of capturing cues that are important for downstream event identification. Therefore, we evaluate several representative systems to compare how different ASR paradigms perform in this setting. Our selection covers a diverse range of approaches: \textbf{Whisper}~\cite{whisper}, a noise-robust end-to-end ASR model; \textbf{Qwen3-ASR}~\cite{qwen3asr}, a recent state-of-the-art system; and \textbf{WavLM}~\cite{wavlm}, a self-supervised learning (SSL)-based speech model.

\vspace{-1mm}
\subsection{LLM Event Identification}
\label{subsec:pipeline_llm}
After obtaining officer-centric segment-level transcripts from the ASR module, we use an LLM to identify the events defined in section~\ref{subsec:corpus_attr}. Given the transcript for a traffic stop, the LLM predicts a binary label for each target event, indicating whether the event occurred during that stop.

This step links spoken content to concrete real-world events and provides an additional perspective on information preservation in the preceding stages. While WER evaluates transcript fidelity, our broader goal is to determine whether the pipeline preserves information needed for downstream traffic-stop analysis. We therefore use the LLM as a transcript-to-event module to assess whether transcripts produced by the preceding stages can support reliable event identification.

\section{Experimental Setup}
\label{sec:setup}


\vspace{-1mm}
\subsection{FG/BG Speaker Diarization}
\label{subsec:setup_sd}

Due to the restrictions on access to raw audio data (see section~\ref{subsec:data_limitation}), the following experiments use only acoustic features, such as each model's mel-spectrogram, as input. 
We segment these features into non-overlapping 10-second windows and label each frame as FG, BG, overlap, or silence/noise. 
For the model architecture, we evaluated several speech foundation models for predicting FG/BG speaker information, including models from the WavLM~\cite{wavlm} and Whisper~\cite{whisper} families. Each model was fine-tuned using low-rank adaptation (LoRA)~\cite{lora} with a rank size of $\alpha=16$ and dropout rate of $0.1$. All models use the same prediction architecture: a weighted-average layer first aggregates representations from all hidden layers, after which a point-wise convolutional neural network maps the aggregated representation to frame-level FG/BG speaker diarization. All models were optimized with AdamW, a learning rate of $5\times10^{-4}$ and an epoch size of 10.

\vspace{-1mm}
\subsection{ASR}
\label{subsec:setup_asr}
To identify the most effective ASR model, we evaluate ASR performance using segments derived from human-annotated timestamps. For each segment, we compare the ASR-generated transcript with the corresponding human-annotated transcript. Although our pipeline is officer-centric, we also evaluate ASR performance on civilian speech to provide a more comprehensive analysis. Since the human annotations group speech by speaker category, each segment can be treated as a single-speaker ASR task.

Specifically, we evaluate three families of ASR models, as described in section~\ref{subsec:pipeline_asr}. The detailed experimental setup for these models is as follows:

\noindent \textbf{Whisper.}
For Whisper, we evaluate models under three adaptation settings: zero-shot inference, full fine-tuning, and parameter-efficient fine-tuning (PEFT). We consider five model sizes: small, medium, large-v2, large-v3, and large-v3-turbo. In total, we report 15 results on our test sets across different combinations of adaptation settings and model sizes, providing the community with a clearer understanding of the trade-off between recognition performance and computational cost.

Specifically, for full fine-tuning, we freeze all positional embeddings as well as the decoder input embeddings to stabilize training. We train all models for 30 epochs to ensure convergence, using the AdamW optimizer with a learning rate of $1\times10^{-5}$ and 100 warm-up steps. For the PEFT setup, we adopt LoRA with rank $r=4$, $\alpha=4$, dropout rate $0.1$, no bias terms, and apply LoRA to the query, key, and value projection matrices in the attention layers. We also train the LoRA models for 30 epochs using AdamW, with a learning rate of $5\times10^{-5}$ and 100 warm-up steps. For inference, we decode each segment using greedy search with a maximum generation length of 256 tokens.

\noindent \textbf{Qwen3-ASR.}
In this work, we test Qwen3-ASR in the zero-shot setting. This provides a reference point for the capability of the latest ASR systems on noisy and egocentric traffic-stop recordings. Specifically, we evaluate the 0.6B and 1.7B models. Following the same protocol, we decode each segment using greedy search with a maximum generation length of 256 tokens.

\noindent \textbf{WavLM.}
For WavLM, we adopt WavLM-Large and use its last-layer representations to train a downstream ASR model with CTC loss. The downstream model consists of a 3-layer Transformer encoder with hidden dimension 512, 8 attention heads, feed-forward dimension 2048, GELU activation, and dropout rate 0.1. We train the model for 50 epochs with a batch size of 16, using the Adam optimizer with a learning rate of $1\times10^{-4}$ and weight decay of $1\times10^{-5}$.

\vspace{-1mm}
\subsection{FG/BG + ASR}
\label{subsec:setup_pipeline}

To evaluate the pipeline as a whole, we assess ASR performance using speech segments predicted by the FG/BG model rather than oracle timestamps. Unlike oracle timestamps, predicted FG/BG segments may contain boundary errors and therefore do not necessarily match the human-annotated segments in either number or timing. As a result, direct segment-level WER computation is not meaningful.

We therefore perform evaluation at the video level. For each traffic stop, we concatenate all ASR-predicted officer transcripts in chronological order and compute WER against the corresponding concatenated human-annotated officer transcripts. This evaluation measures how well the full pipeline preserves officer spoken content despite errors introduced by speaker diarization. We do not compute video-level WER for civilian speech because BG speech often involves multiple speakers and is difficult to attribute reliably at the video level.
\vspace{-1mm}
\subsection{LLM Event Identification}
\label{subsec:setup_llm}

\noindent \textbf{Setup.}
Given the transcripts produced by the preceding stages and the event definitions described in section~\ref{subsec:corpus_attr}, we use an LLM to identify procedurally important events in each traffic stop. To better understand and interpret its predictions, we additionally require the LLM to provide a brief explanation supporting each decision.

On the other hand, to examine how upstream errors affect downstream event identification, we compare LLM performance across input conditions with different levels of human annotation and automation.
We use compact input names to describe these settings. \textbf{Human} denotes human-annotated officer-only transcripts. \textbf{Oracle-ASR} denotes ASR transcripts generated from oracle officer speech segments. \textbf{FG/BG-ASR} denotes the fully automatic setting, where officer speech segments are predicted by the FG/BG model and then transcribed by ASR. This comparison allows us to isolate how segmentation and transcription errors affect event detection.

\noindent \textbf{Model Size and Hyperparameters.}
For LLM-based event identification, we evaluate Qwen3.8-27B~\cite{qwen38}, Qwen3-14B~\cite{qwen3llm}, and Gemma-4-12B-it~\cite{gemma4} in thinking mode. To examine how LLM capability affects event identification performance, we additionally evaluate Qwen3-14B in non-thinking mode (see section~\ref{subsec:llm_capability}). We include models from two different model families to assess the robustness of our automatic pipeline outputs and to determine whether event identification performance is sensitive to model choice (see section~\ref{subsec:llm_variants}).

For all models, we set both the maximum context length and generation length to 40,960 tokens. During decoding, we follow the recommended sampling configurations for each model. For Qwen3.8-27B, we use thinking mode with temperature $=1.0$, top-$p=0.95$, top-$k=20$, min-$p=0.0$, presence penalty $=0.0$, and repetition penalty $=1.0$. We set the reasoning effort to \textit{medium} to balance accuracy and efficiency. For Qwen3-14B, we use temperature $=0.6$, top-$p=0.95$, top-$k=20$, and min-$p=0$ in thinking mode, and temperature $=0.7$, top-$p=0.8$, top-$k=20$, and min-$p=0$ in non-thinking mode. For Gemma-4-12B-it, we use temperature $=1.0$, top-$p=0.95$, and top-$k=64$. We run each experiment with three different random seeds to assess result stability. The system and user prompts are provided in the supplementary material.

\section{Results}
\label{sec:result}
\vspace{-1mm}
\subsection{FG/BG Speaker Diarization}
\label{subsec:fgbg_result}
\begin{table*}[t]
\centering
\caption{FG/BG diarization errors across different speech foundation models. Reported values are missed detection, false alarm, FG/BG speaker confusion, and overall diarization error (\%).}
\label{tab:officer_civilian_fgbg}
    \resizebox{0.98\linewidth}{!}{
    \begin{tabular}{lcccc}
    \toprule
    \rowcolor{headergray}
    \textbf{Model} & \textbf{Missed Detection} & \textbf{False Alarm} & \textbf{FG/BG Speaker Confusion} & \textbf{Diarization Error} \\
    \midrule
    \rowcolor{rowgray}
    WavLM & 80.7 & 69.2 & 7.0  & 157.0 \\
    Whisper-base & 17.9 & 25.9 & 11.0 & 54.7 \\
    \rowcolor{rowgray}
    Whisper-small & 14.2 & 30.1 & 9.1 & 53.4 \\
    Whisper-large-v2 & 15.0 & 24.1 & 7.2 & 46.3 \\
    \rowcolor{rowgray}
    Whisper-large-v3 & 16.9 & 21.2 & 6.8 & 44.9 \\
    \bottomrule
    \end{tabular}
}

    \vspace{-3mm}
\end{table*}

In Table~\ref{tab:officer_civilian_fgbg}, we present the diarization error rate (DER) of our FG/BG diarization models. To provide a more detailed analysis of the error patterns, we further report missed detection, false alarm, FG/BG speaker confusion, and the overall DER, defined as the sum of these error components. Among the Whisper-based models, Whisper-large-v3 achieves the best overall performance, with a DER of 44.9\%, consisting of 16.9\% missed detection, 21.2\% false alarm, and 6.8\% FG/BG speaker confusion. Whisper-large-v2 follows with a DER of 46.3\%, while Whisper-base and Whisper-small obtain higher DERs of 54.7\% and 53.4\%, respectively. Moreover, we also experimented with the WavLM-based representations, and observed that the WavLM model yields substantially poorer results compared to Whisper-family models. Specifically, the WavLM-based representation is unreliable for voice activity detection, yielding an error rate above 50\% for both missed detection and false alarms.

Across all Whisper-based models, false alarms are consistently the largest error component, ranging from 21.2\% to 30.1\%. A high false alarm suggests a considerable portion of the diarization error comes from non-speech acoustic content being incorrectly interpreted as speech. This is probably due to the strong background noise during the deployment. In contrast, FG/BG speaker confusion is consistently the smallest component, decreasing from 11.0\% for Whisper-base to 6.8\% for Whisper-large-v3. This suggests that, once speech is detected, the model is relatively effective at distinguishing the primary officer from other speakers in the scene.
\vspace{-1mm}
\subsection{ASR}
\label{subsec:asr_result}
\begin{table}[t]
\centering
\caption{ASR performance on officer and civilian speech across different models. Reported values are test-set WER (\%).}
\label{tab:asr}
\resizebox{\linewidth}{!}{\begin{tabular}{lcc}

\toprule

\rowcolor{headergray}

\textbf{Model} & \textbf{Officer} & \textbf{Civilian} \\

\midrule

\rowcolor{softpink}

\multicolumn{3}{l}{\textbf{Zero-shot}} \\

\rowcolor{rowgray}

Qwen-0.6B & 31.75 & 49.52 \\

Qwen-1.7B & \textbf{28.63} & \textbf{46.28} \\

\rowcolor{rowgray}

Whisper-small & 41.94 & 61.29 \\

Whisper-medium & 35.03 & 57.01 \\

\rowcolor{rowgray}

Whisper-large-v2 & 33.02 & 57.06 \\

Whisper-large-v3 & 30.00 & 50.89 \\

\rowcolor{rowgray}

Whisper-large-v3-turbo & 32.25 & 52.55 \\

\midrule

\rowcolor{softyellow}

\multicolumn{3}{l}{\textbf{Full fine-tune}} \\

\rowcolor{rowgray}

Whisper-small & 32.44 & 53.53 \\

Whisper-medium & 26.07 & 44.28 \\

\rowcolor{rowgray}

Whisper-large-v2 & 26.51 & \textbf{43.15} \\

Whisper-large-v3 & \textbf{24.74} & 43.99 \\

\rowcolor{rowgray}

Whisper-large-v3-turbo & 26.40 & 44.86 \\

\midrule

\rowcolor{modelblue}

\multicolumn{3}{l}{\textbf{PEFT}} \\

\rowcolor{rowgray}

WavLM & 58.49 & 76.22 \\

Whisper-small & 39.82 & 68.59 \\

\rowcolor{rowgray}

Whisper-medium & 28.23 & 48.24 \\

Whisper-large-v2 & 25.68 & 47.64 \\

\rowcolor{rowgray}

Whisper-large-v3 & \textbf{24.81} & \textbf{43.74} \\

Whisper-large-v3-turbo & 27.89 & 50.50 \\

\bottomrule

\end{tabular}
}
\vspace{-3mm}
\end{table}

In Table~\ref{tab:asr}, we present ASR results for officer and civilian speech across models and adaptation settings. In the zero-shot setting, Qwen3-ASR-1.7B achieves the best performance for both speaker groups, with a WER of 28.63\% for officer speech and 46.28\% for civilian speech. This demonstrates the strong generalization ability of the latest ASR models. In the full fine-tuning setting, Whisper-large-v3 achieves the best performance on officer speech with a WER of 24.74\%, while Whisper-large-v2 performs best on civilian speech with a WER of 43.15\%. Finally, in the PEFT setting, Whisper-large-v3 achieves the best performance for both officer and civilian speech, with WERs of 24.81\% and 43.74\%, respectively. Notably, PEFT achieves performance very close to full fine-tuning while updating less than 0.2\% of the parameters.
\vspace{-1mm}
\subsection{FG/BG + ASR}
\label{subsec:pipeline_result}
\begin{table}[t]
\centering
\caption{WER comparison between oracle-timestamp ASR and the fully automatic FG/BG + ASR pipeline.}
\resizebox{0.8\linewidth}{!}{%
\begin{tabular}{lc}
\toprule
\rowcolor{softgreen}
\textbf{Input} & \textbf{Video-level WER (\%)} \\
\midrule
\rowcolor{rowgray}
Oracle-ASR & 23.87 \\
FG/BG-ASR & 59.94 \\
\bottomrule
\end{tabular}%
}

\label{tab:pipeline_wer}
\vspace{-3mm}
\end{table}
Based on the results in section~\ref{subsec:fgbg_result} and section~\ref{subsec:asr_result}, we construct officer-centric video-level transcripts by combining our best-performing Whisper-large-v3 FG/BG model with the fully fine-tuned Whisper-large-v3 ASR model, following the pipeline described in section~\ref{subsec:setup_pipeline}. For comparison, we also evaluate a baseline that applies the same ASR model with oracle speech timestamps to isolate the error source. Table~\ref{tab:pipeline_wer} reports the resulting video-level WER for both settings.

The officer-centric video-level WER differs substantially between the two settings. The Oracle-ASR baseline achieves a WER of $23.87\%$, whereas the fully automatic FG/BG+ASR pipeline reaches $59.94\%$. Because both settings use the same ASR model, this gap primarily reflects differences between human-annotated and model-predicted speech segmentation.

To better understand the source of this degradation, Table~VI in the supplementary material provides a detailed decomposition of the ASR errors. The most notable difference is in the insertion rate: Oracle-ASR has an insertion rate of only $4.77\%$, compared with $35.41\%$ for FG/BG+ASR. This suggests that the fully automatic pipeline generates a substantial amount of non-relevant transcript.

Combined with our finding in Section~\ref{subsec:fgbg_result} that the FG/BG diarization model exhibits a high false-alarm rate, this result indicates that segmentation errors are a major source of downstream ASR errors. In particular, the FG/BG model may pass segments without primary-officer speech to the ASR model, which can then produce insertions by transcribing speech from other speakers or hallucinating speech from non-speech BG audio. Overall, these results suggest that the quality of FG/BG segmentation remains a major bottleneck in building a fully automatic pipeline, consistent with prior work~\cite{stanford_pipeline}.
We will discuss the interpretation and implications of these error metrics in more detail in Section~\ref{subsec:error_metric_discussion}.
\vspace{-1mm}
\subsection{LLM Event Identification}
\label{subsec:llm_result}
\begin{table*}[t]
\centering
\caption{F1 scores for LLM-based traffic-stop event identification. Results are reported as the mean and standard deviation across three random seeds, and the final column gives the unweighted macro-average over the five event categories. }
\label{tab:llm_result}
    \resizebox{\textwidth}{!}{%
\begin{tabular}{lccccc|c}
\toprule
\rowcolor{headergray}
\textbf{Input} 
& \textbf{Step Out} 
& \textbf{Handcuffed} 
& \textbf{Parole/Prob.} 
& \textbf{Weapon Inq.} 
& \textbf{DUI Inq.} 
& \textbf{Macro F1.} \\
\midrule

\rowcolor{softpink}
\multicolumn{7}{l}{\textbf{Qwen3.8-27B}} \\
\rowcolor{rowgray}
Human & $0.796{\scriptstyle \pm 0.002}$ & $0.630{\scriptstyle \pm 0.006}$ & $0.862{\scriptstyle \pm 0.003}$ & $0.762{\scriptstyle \pm 0.007}$ & ${0.673}{\scriptstyle \pm 0.010}$ & $0.745{\scriptstyle \pm 0.005}$ \\
Oracle-ASR & $0.770{\scriptstyle \pm 0.011}$ & $0.615{\scriptstyle \pm 0.009}$ & $0.824{\scriptstyle \pm 0.005}$ & $0.673{\scriptstyle \pm 0.019}$ & $0.604{\scriptstyle \pm 0.014}$ & $0.697{\scriptstyle \pm 0.004}$ \\
\rowcolor{rowgray}
FG/BG-ASR & $0.812{\scriptstyle \pm 0.007}$ & ${0.665}{\scriptstyle \pm 0.010}$ & $0.863{\scriptstyle \pm 0.001}$ & $0.739{\scriptstyle \pm 0.016}$ & $0.667{\scriptstyle \pm 0.018}$ & ${0.749}{\scriptstyle \pm 0.009}$ \\
\midrule

\rowcolor{softyellow}
\multicolumn{7}{l}{\textbf{Qwen3-14B}} \\
\rowcolor{rowgray}
Human & ${0.827}{\scriptstyle \pm 0.009}$ & $0.422{\scriptstyle \pm 0.017}$ & $0.853{\scriptstyle \pm 0.007}$ & ${0.767}{\scriptstyle \pm 0.012}$ & $0.519{\scriptstyle \pm 0.019}$ & $0.678{\scriptstyle \pm 0.006}$ \\
Oracle-ASR & $0.781{\scriptstyle \pm 0.008}$ & $0.405{\scriptstyle \pm 0.007}$ & $0.840{\scriptstyle \pm 0.001}$ & $0.695{\scriptstyle \pm 0.015}$ & $0.485{\scriptstyle \pm 0.015}$ & $0.641{\scriptstyle \pm 0.004}$ \\

FG/BG-ASR & $0.825{\scriptstyle \pm 0.015}$ & $0.433{\scriptstyle \pm 0.003}$ & ${0.865}{\scriptstyle \pm 0.001}$ & $0.739{\scriptstyle \pm 0.010}$ & ${0.627}{\scriptstyle \pm 0.022}$ & $0.698{\scriptstyle \pm 0.002}$ \\
\midrule

\rowcolor{modelblue}
\multicolumn{7}{l}{\textbf{Qwen3-14B (Non-Thinking)}} \\
\rowcolor{rowgray}
Human & $0.836{\scriptstyle \pm 0.003}$ & $0.342{\scriptstyle \pm 0.012}$ & $0.843{\scriptstyle \pm 0.003}$ & $0.761{\scriptstyle \pm 0.000}$ & $0.506{\scriptstyle \pm 0.000}$ & $0.658{\scriptstyle \pm 0.003}$ \\
Oracle-ASR & $0.825{\scriptstyle \pm 0.003}$ & $0.301{\scriptstyle \pm 0.015}$ & $0.828{\scriptstyle \pm 0.000}$ & $0.683{\scriptstyle \pm 0.005}$ & $0.429{\scriptstyle \pm 0.003}$ & $0.613{\scriptstyle \pm 0.003}$ \\
\rowcolor{rowgray}
FG/BG-ASR & $0.818{\scriptstyle \pm 0.014}$ & $0.327{\scriptstyle \pm 0.012}$ & $0.848{\scriptstyle \pm 0.003}$ & $0.704{\scriptstyle \pm 0.004}$ & $0.536{\scriptstyle \pm 0.008}$ & $0.647{\scriptstyle \pm 0.007}$ \\
\midrule

\rowcolor{softgreen}
\multicolumn{7}{l}{\textbf{Gemma-4-12B-it}} \\
\rowcolor{rowgray}
Human & $0.737{\scriptstyle \pm 0.013}$ & $0.576{\scriptstyle \pm 0.016}$ & $0.807{\scriptstyle \pm 0.009}$ & $0.761{\scriptstyle \pm 0.019}$ & $0.623{\scriptstyle \pm 0.014}$ & ${0.701}{\scriptstyle \pm 0.008}$ \\
Oracle-ASR & $0.671{\scriptstyle \pm 0.035}$ & $0.551{\scriptstyle \pm 0.026}$ & $0.736{\scriptstyle \pm 0.018}$ & $0.623{\scriptstyle \pm 0.031}$ & $0.556{\scriptstyle \pm 0.012}$ & $0.628{\scriptstyle \pm 0.017}$ \\
\rowcolor{rowgray}
FG/BG-ASR & $0.709{\scriptstyle \pm 0.041}$ & ${0.600}{\scriptstyle \pm 0.013}$ & $0.773{\scriptstyle \pm 0.024}$ & $0.671{\scriptstyle \pm 0.033}$ & $0.616{\scriptstyle \pm 0.050}$ & $0.674{\scriptstyle \pm 0.028}$ \\
\midrule
\rowcolor{baselinegray}
Always Yes
& $0.725$ 
& $0.659$ 
& $0.672$ 
& $0.644$ 
& $0.471$ 
& $0.634$ \\
\bottomrule
\end{tabular}%
}
\vspace{-3mm}
\end{table*}

In Table~\ref{tab:llm_result}, we present the LLM-based event identification results. As described in Section~\ref{subsec:setup_llm}, we compare performance across input conditions with varying levels of human annotation and automation to assess how effectively the pipeline preserves information required for downstream event identification. To contextualize the reported F1 scores, we also include an Always-Yes baseline, which predicts every event as present for every traffic stop. Its performance is calculated from the test-set label distribution reported in Table~\ref{tab:test_label_distribution}.

Overall, Qwen3.8-27B achieves the strongest performance, with a macro F1 of $0.745$ using human transcripts and $0.749$ under the fully automatic FG/BG-ASR setting. Notably, its performance does not degrade when replacing human-annotated inputs with automatically generated officer-speech segments and transcripts. A similar trend is observed for Qwen3-14B, whose macro F1 increases from $0.678$ with human transcripts to $0.698$ with FG/BG-ASR. Gemma-4-12B-it shows a modest decrease from $0.701$ to $0.674$ under the same transition. Importantly, all three models under the fully automatic setting outperform the Always-Yes baseline macro F1 of $0.634$, indicating that their performance cannot be explained solely by event prevalence. Taken together, the comparable performance between human-annotated inputs and the fully automatic pipeline across different model families and model sizes suggests that the proposed pipeline preserves substantial task-relevant information for downstream event identification and supports higher-level analysis.

The supplementary material provides complete ASR results with error decomposition, detailed LLM event identification results, and the full inference prompts. It also examines the effects of civilian speech and speaker tags and presents confusion matrix analyses to characterize event-specific errors across input conditions.

\section{Analysis and Discussion}
\label{sec:discussion}
\vspace{-1mm}
\subsection{LLM Choice and Reasoning Mode}
\label{subsec:llm_capability}

To analyze the LLM capability for event identification, in Table~\ref{tab:llm_result}, we compare three configurations from the same Qwen family: Qwen3-14B in non-thinking mode, Qwen3-14B in thinking mode, and the larger Qwen3.8-27B model. 

The absolute event-identification performance changes substantially across these LLM configurations. With human transcripts as input, macro F1 increases from $0.658$ to $0.678$ when Qwen3-14B by enabling thinking mode, and further to $0.745$ for Qwen3.8-27B. A similar ordering is observed under the fully automatic FG/BG-ASR condition, where macro F1 increases from $0.647$ to $0.698$ and $0.749$, respectively.

The key finding is that our automatic transcripts perform comparably to human transcripts for event identification across these configurations. This suggests that the transcripts produced by our pipeline retain sufficient task-relevant information and that transcript quality is not the primary bottleneck in the evaluated setting. Moreover, the performance gains observed with larger, more capable LLMs are also reflected when using our automatic transcripts, suggesting that our pipeline can support improvements in downstream event identification as LLM capabilities advance. Due to data-use restrictions and computational resource limitations, we are unable to evaluate larger LLMs or closed-source models. Nevertheless, these results suggest that stronger LLMs may further improve event identification while continuing to use the transcripts generated by our fully automatic pipeline.

\noindent\textbf{Model-family comparison.}
\label{subsec:llm_variants}
We compare the behavior of different LLM variants under the fully automatic FG/BG-ASR setting. We focus on Qwen3-14B and Gemma-4-12B-it in thinking mode, as they have comparable model sizes. As shown in Table~\ref{tab:llm_result}, Qwen3-14B achieves stronger overall performance, with a macro F1 of $0.698$, compared with $0.674$ for Gemma-4-12B-it. 
However, a higher overall macro F1 does not imply uniformly better performance across all event categories. Gemma-4-12B-it performs more stably across events and achieves stronger results on some categories, particularly \textit{handcuffed} and \textit{DUI inquiry}, under several input conditions. These differences suggest that different model families may be sensitive to different types of event cues. 
\vspace{-1mm}
\subsection{Interpreting Event Identification under Automatic Inputs}
\label{subsec:coverage_analysis}

The quantitative results above show that the fully automatic FG/BG-ASR pipeline performs surprisingly well: it achieves performance comparable to fully human-annotated inputs and even outperforms the Oracle-ASR setting in some cases. This is unexpected because we originally anticipated that errors introduced by FG/BG segmentation and ASR would accumulate and degrade downstream event identification. To better understand why this does not always happen, we qualitatively analyze the LLM's predictions and the evidence it provides for its decisions.

\noindent\textbf{Officer-centric limitation.}
When comparing Oracle-ASR and FG/BG-ASR inputs, we observe that FG/BG-ASR often produces longer transcripts because the FG/BG model may retain additional speech segments beyond the annotated officer-only regions. Although some of these additional segments can be noisy, our qualitative inspection shows that they can also contain event-relevant information excluded by the oracle timestamps. For example, the phrase ``\textit{No weapons on you or anything, right?}'' appears in the FG/BG-ASR transcript but is absent from the oracle timestamp regions, even though it provides direct evidence for a \textit{Weapon Inquiry} event.
This phenomenon is closely related to the ego-centric nature of the dataset. As described in section~\ref{sec:dataset}, the recordings are collected from BWCs and primarily capture the speech of the officer wearing the camera. However, traffic stops may involve multiple officers, and event-relevant statements can be made by another officer or by a speaker not covered by the officer-centric oracle timestamps. As a result, relying only on the speech of the camera-wearing officer can omit information important for event identification.

\vspace{-1mm}
\subsection{Event-Specific Failure Cases}
\label{subsec:event_failures}

We next examine whether event-identification errors arise from information loss in the automatic pipeline or from limitations in the LLM's capability. Specifically, we manually inspect whether the transcript contains phrases relevant to the target event and, when such evidence is present, whether the LLM interprets it correctly when making its final prediction.

Our analysis identifies both types of errors, with their prevalence varying across event categories. For \textit{Handcuffed}, relevant textual evidence is absent from the transcript in many failure cases, preventing the LLM from making a correct prediction. This is unsurprising because handcuffing is often conveyed through visual actions rather than explicit speech. The limited availability of verbal evidence likely contributes to the low recall (see Figs.~3 and~4 in the supplementary material) observed for this event and may help explain why neither Qwen3-14B nor Gemma-4-12B-it outperforms the Always-Yes baseline on \textit{Handcuffed}.

On the other hand, for other events, such as \textit{DUI Inquiry}, the relevant evidence is often present in the transcript, but the LLM still produces an incorrect prediction because of faulty interpretation. For example, in one traffic stop with a ground-truth label of `Yes', the LLM predicts `No' and provides the following explanation: \textit{The transcript mentions ``he is sure he does not have drugs,'' but this refers to drug possession, not alcohol/drug use related to driving (DUI).} In this case, the automatic transcript preserves an event-relevant reference to drugs, but the model interprets the event definition too narrowly. The error therefore arises from the LLM's reasoning rather than information loss in the upstream pipeline. This suggests that stronger reasoning and reliable adherence to the event definitions could further improve event identification.
\vspace{-1mm}
\subsection{Event-Conditioned Error Analysis}

\label{subsec:error_analysis}

\begin{figure*}[t]
    \centering
    \includegraphics[width=\textwidth]{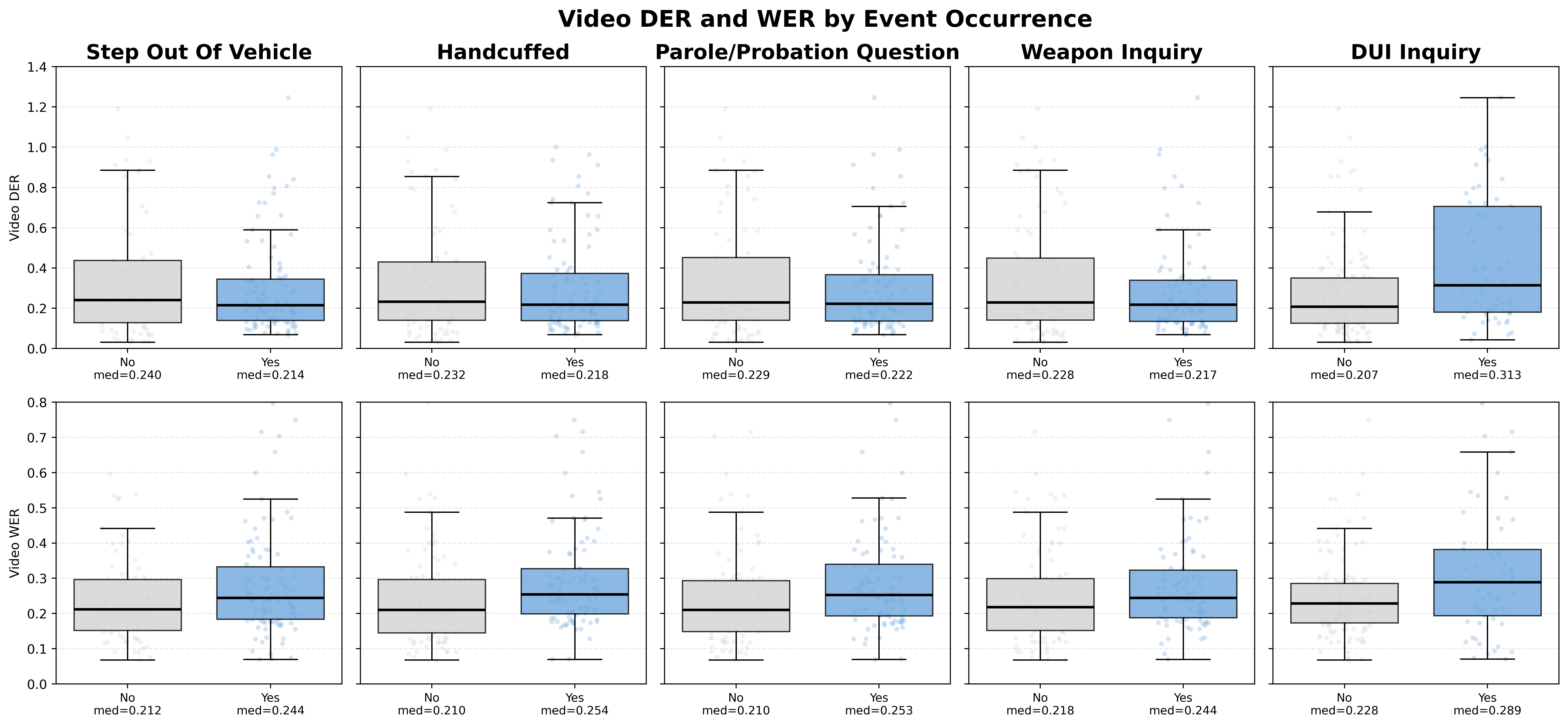}
    \caption{Distribution of video-level DER (top) and WER (bottom) grouped by the occurrence of five traffic-stop events. For each event, recordings are divided according to whether the event is absent (\text{No}) or present (\text{Yes}), with the corresponding median shown below each box.}
    \label{fig:error_analysis}
    \vspace{-3mm}
\end{figure*}

We investigate whether speaker diarization and ASR performance vary with the occurrence of specific traffic-stop events. Figure~\ref{fig:error_analysis} compares the distributions of video-level DER and WER between recordings in which each event is present and those in which it is absent.

For ASR, under Oracle-ASR setup, videos containing the event consistently exhibit higher median WER across all five event categories. The median WER increases from 21.2\% to 24.4\% for \textit{Step Out of Vehicle}, from 21.0\% to 25.4\% for \textit{Handcuffed}, from 21.0\% to 25.3\% for \textit{Parole/Probation Question}, and from 21.8\% to 24.4\% for \textit{Weapon Inquiry}. The largest difference is observed for \textit{DUI Inquiry}, where the median WER increases from 22.8\% when the event is absent to 28.9\% when it is present.

In contrast, speaker diarization does not exhibit the same consistent pattern. For the first four event categories, the median DER is similar or slightly lower when the event is present. \textit{DUI Inquiry} is a notable exception: recordings containing this event exhibit substantially higher errors for both speaker diarization and ASR, with the median DER increasing from 0.207 to 0.313 and the median WER increasing from 22.8\% to 28.9\%. Manual inspection of a subset of these recordings did not reveal an obvious characteristic that could explain this degradation, and further investigation is needed to identify its underlying cause.

Importantly, these differences should not be interpreted as evidence that the events themselves cause higher error rates. Rather, the occurrence of certain events may be associated with acoustic, conversational, or interactional conditions that make speaker diarization and ASR more challenging.
\vspace{-1mm}
\subsection{Implications of Error Metrics for Real-World Use}

\label{subsec:error_metric_discussion}

In this section, we discuss how different error patterns in ASR translate into practical consequences for traffic-stop analysis. In this setting, automatically generated transcripts can serve two related but distinct purposes: \textbf{information preservation} and \textbf{evidentiary reliability}. The former concerns whether the transcript preserves sufficient semantic information from the interaction to support downstream analysis. The latter concerns whether the transcript accurately represents what a specific speaker actually said, which is particularly important when transcripts are used to support review, transparency, and accountability.

These two objectives impose different requirements on the transcription pipeline. Information preservation primarily requires that the content relevant to downstream analysis is retained, even if individual words or speaker assignments are imperfect. We evaluate this aspect through LLM-based event identification (Section~\ref{subsec:llm_result}), which measures whether procedurally relevant events can still be identified from automatically generated transcripts. In contrast, evidentiary reliability requires both accurate lexical content and correct speaker attribution. We therefore evaluate this aspect using the end-to-end target speaker WER of the full pipeline (Section~\ref{subsec:pipeline_result}).

Our results suggest that the proposed pipeline performs substantially better with respect to information preservation than evidentiary reliability. For event identification, the automatically generated transcripts retain sufficient information for the LLM to identify the target events. However, the relatively high target speaker WER of the full pipeline indicates that the generated transcripts are not yet sufficiently reliable for applications that require precise attribution of utterances to individual speakers.

In particular, the high insertion and substitution rates reported in Table~VI in the supplementary material are especially concerning from an accountability perspective. Insertions may introduce words that were never spoken and substitutions may attribute incorrect lexical content to a speaker. Such errors can alter the apparent meaning of an utterance and therefore undermine the reliability of the transcript as a factual record of an interaction.

These findings highlight an important distinction between building speech-processing systems that preserve enough information for automated behavioral analysis and building systems that produce reliable speaker-attributed transcripts to support accountability. We encourage future work to evaluate both objectives explicitly and to further investigate error metrics and modeling approaches that better capture the requirements of accountability-oriented applications.

\section{Conclusion}
We introduced $\text{TSA}^2$, a large-scale speech-based analysis of real-world traffic stops comprising quality-controlled annotations of over 1,000 LAPD BWC recordings and a cascaded pipeline integrating FG/BG speaker diarization, ASR, and LLM-based event identification. We evaluated multiple speech foundation models, ASR adaptation strategies, and LLM configurations, examining both individual components and the full pipeline under varying levels of human annotation and automation. Fine-tuned Whisper-large-v3 achieved an officer-speech WER of 24.74\%, while PEFT attained a comparable 24.81\%. Across five procedural events, the fully automatic pipeline achieved a macro-F1 of 0.749, compared with 0.745 using human-annotated inputs with the same LLM. We further analyzed event-conditioned speech-processing errors, LLM capability and model differences, and investigated qualitative failure cases. These analyses suggest that automatic transcripts preserve substantial event-relevant information, while segmentation errors, LLM interpretation, and limited verbal evidence remain important challenges. Our findings support scalable traffic-stop analysis using our pipeline while highlighting that reliable, speaker-attributed transcription requires further improvement.

\section*{Acknowledgments}
This work is supported by National Science Foundation CIVIC and Smart and Connected Communities programs (Award numbers 2531357, 2322026, and 2228785); Arnold Ventures; Microsoft Justice Reform Initiative; USC Zumberge Interdisciplinary Fund; and Google Award for Inclusion Research.


\vspace{-2mm}
\section{Limitation \& Future work}
\subsection{Data Limitation}
\label{subsec:data_limitation}

Due to the sensitive nature of traffic-stop recordings, the corpus used in this work cannot be publicly released and is accessible only within an approved environment under established data-use protocols. These recordings may contain personally identifiable information, private conversations, and other sensitive details concerning the civilians and officers involved. Consequently, all data processing is subject to strict privacy and security requirements.

In addition, we do not have direct access to the raw audio waveforms. Instead, acoustic features are extracted within the LAPD-controlled environment, and our models can operate only on these representations. We are prohibited from performing any operation intended to reconstruct, invert, or otherwise recover the original waveforms from the extracted features. This restriction limits the range of techniques that can be applied for improving speaker diarization and ASR.

Finally, because the audio, transcripts and annotations may still contain sensitive personal information, we cannot use API-based LLMs that require data to be transmitted to external servers. This constraint prevents us from evaluating strong closed-source models, even though they may offer stronger reasoning or instruction-following capabilities. We therefore conduct all LLM-based experiments using locally deployable models to ensure that sensitive information remains within the approved computing environment.

To complement the findings reported in this work and enable reproducible comparisons beyond the restrictions of the current corpus, we are developing a separate, openly accessible traffic-stop analysis benchmark based on publicly available BWC recordings and human annotations. The annotation protocol will closely follow the one used in this study, while the use of publicly available data will facilitate broader model evaluation and comparison. We plan to evaluate the models considered in this paper on the open benchmark and extend the comparison to additional state-of-the-art and closed-source models. This effort will provide a clearer picture of how current speech technologies perform on real-world BWC data, while enabling the research community to train, evaluate, and advance models for this domain.
\vspace{-2mm}
\subsection{Limited Modality}

This work focuses on the speech modality, although visual information is also essential for comprehensive traffic-stop analysis. Speech captures verbal commands, questions, responses, and other linguistic cues, whereas video can provide complementary evidence that may not be explicitly expressed in the transcript. For example, actions such as exiting a vehicle, being placed in handcuffs, changes in physical positioning, gestures, and other nonverbal behaviors may be visible in the recording even when they are not verbally described. The absence of this visual context may therefore limit performance on events that are primarily conveyed through physical actions.

We are separately investigating vision-based approaches for analyzing BWC recordings, and this work will be presented as an independent study focused on the visual modality. Our longer-term objective is to integrate the speech and vision modalities into a unified multimodal framework.
\vspace{-2mm}
\subsection{Officer-Centric Formulation}

A further limitation of this work is its officer-centric formulation. Because BWCs are positioned on the camera-wearing officer, the microphone typically captures that officer's speech more clearly than speech from civilians, passengers, or other officers. These non-camera-wearing speakers may be farther from the microphone, speak at lower volumes, overlap with one another, or be obscured by environmental noise. Moreover, multiple speakers may be grouped within the BG channel, making reliable speaker attribution and transcription difficult even for human annotators. Given these physical recording constraints and our experimental design, which treats the camera-wearing officer as FG and all other speakers as BG, this work focuses primarily on officer speech and provides a more limited analysis of BG speech. 

In future work, we plan to develop more reliable approaches to BG-speech modeling, including improved speech detection, speaker attribution, and ASR for non-camera-wearing speakers, particularly civilians. Civilian speech is essential for understanding the full dynamics of traffic-stop interactions: civilian responses can contextualize officer actions, reveal how participants interpret the encounter, and support analyses of emotion-related attributes annotated in the broader project, such as perceived fear, anger, and respect. These dimensions are important because the experiences of both officers and civilians are shaped by the interaction as a whole, rather than by officer speech alone. 

\clearpage
\bibliographystyle{IEEEtran}
\bibliography{output}
\clearpage

\section{Supplementary Material}



\subsection{Full ASR Result}

\begin{table*}[h]
\centering
\caption{ASR performance and error decomposition across model architectures and adaptation strategies. We report test-set word error rate (WER), together with insertion, deletion, and substitution error rates (\%).}
\label{appen_tab:asr_full}
\resizebox{0.8\textwidth}{!}{
\begin{tabular}{lcccc}
\toprule
\rowcolor{headergray}
\textbf{Model} & \textbf{WER} & \textbf{Insertion} & \textbf{Deletion} & \textbf{Substitution} \\
\midrule

\rowcolor{softpink}
\multicolumn{5}{l}{\textbf{Zero-shot}} \\

\rowcolor{rowgray}
Qwen-0.6B & 31.75 & 3.95 & 13.40 & 14.40 \\

Qwen-1.7B & \textbf{28.63} & 3.99 & 12.55 & 12.09 \\

\rowcolor{rowgray}
Whisper-small & 41.94 & 8.13 & 17.18 & 16.62 \\

Whisper-medium & 35.03 & 5.74 & 16.25 & 13.05 \\

\rowcolor{rowgray}
Whisper-large-v2 & 33.02 & 5.69 & 14.45 & 12.88 \\

Whisper-large-v3 & 30.00 & 4.43 & 14.21 & 11.36 \\

\rowcolor{rowgray}
Whisper-large-v3-turbo & 32.25 & 4.91 & 15.51 & 11.84 \\

\midrule

\rowcolor{softyellow}
\multicolumn{5}{l}{\textbf{Full fine-tune}} \\

\rowcolor{rowgray}
Whisper-small & 32.44 & 9.98 & 7.42 & 15.04 \\

Whisper-medium & 26.07 & 6.11 & 7.27 & 12.69 \\

\rowcolor{rowgray}
Whisper-large-v2 & 26.51 & 7.32 & 6.82 & 12.37 \\

Whisper-large-v3 & \textbf{24.74} & 5.54 & 7.21 & 11.99 \\

\rowcolor{rowgray}
Whisper-large-v3-turbo & 26.40 & 5.41 & 8.15 & 12.84 \\

\midrule

\rowcolor{modelblue}
\multicolumn{5}{l}{\textbf{PEFT}} \\

\rowcolor{rowgray}
WavLM & 58.49 & 4.72 & 28.49 & 25.28 \\

Whisper-small & 39.82 & 15.56 & 7.45 & 16.81 \\

\rowcolor{rowgray}
Whisper-medium & 28.23 & 6.08 & 9.91 & 12.24 \\

Whisper-large-v2 & 25.68 & 7.49 & 6.40 & 11.79 \\

\rowcolor{rowgray}
Whisper-large-v3 & \textbf{24.81} & 6.13 & 7.77 & 10.91 \\

Whisper-large-v3-turbo & 27.89 & 8.63 & 7.95 & 11.31 \\

\midrule

\rowcolor{softgreen}
\multicolumn{5}{l}{\textbf{Video level}} \\
\rowcolor{rowgray}
Oracle-ASR & 23.87 & 4.77 & 6.44 & 12.66 \\

FG/BG-ASR & 59.94 & 35.41 & 9.91 & 14.62 \\
\bottomrule
\end{tabular}
}

\end{table*}

Table~\ref{appen_tab:asr_full} summarizes test-set ASR performance across zero-shot, full fine-tuning, and parameter-efficient fine-tuning (PEFT) settings, reporting WER and its insertion, deletion, and substitution components. It also includes video-level results under oracle and automatic FG/BG segmentation.

\subsection{LLM Event Identification}

\begin{table*}[h]
\centering
\caption{Event-level F1 scores for LLM-based traffic-stop event identification. 
The final column reports the macro-average across the five event categories. Best results across all rows are shown in bold blue.}
\label{appen_tab:llm_result_full}
    \resizebox{\textwidth}{!}{%
\begin{tabular}{lccccc|c}
\toprule
\rowcolor{headergray}
\textbf{Input} 
& \textbf{Step Out} 
& \textbf{Handcuffed} 
& \textbf{Parole/Prob.} 
& \textbf{Weapon Inq.} 
& \textbf{DUI Inq.} 
& \textbf{Macro F1.} \\
\midrule
\rowcolor{softpink}
\multicolumn{7}{l}{\textbf{Qwen3-14B}} \\
\rowcolor{rowgray}
Human & $\mathbf{0.827}{\scriptstyle \pm 0.009}$ & $0.422{\scriptstyle \pm 0.017}$ & $0.853{\scriptstyle \pm 0.007}$ & $0.767{\scriptstyle \pm 0.012}$ & $0.519{\scriptstyle \pm 0.019}$ & $0.678{\scriptstyle \pm 0.006}$ \\
\quad + Civilian & $0.819{\scriptstyle \pm 0.013}$ & $0.452{\scriptstyle \pm 0.018}$ & $\mathbf{0.866}{\scriptstyle \pm 0.010}$ & $\mathbf{0.775}{\scriptstyle \pm 0.011}$ & $0.605{\scriptstyle \pm 0.007}$ & $0.704{\scriptstyle \pm 0.003}$ \\
\rowcolor{rowgray}
\quad + Speaker Tags & $0.824{\scriptstyle \pm 0.018}$ & $0.423{\scriptstyle \pm 0.006}$ & $0.846{\scriptstyle \pm 0.004}$ & $0.774{\scriptstyle \pm 0.027}$ & $0.621{\scriptstyle \pm 0.009}$ & $0.697{\scriptstyle \pm 0.013}$ \\
Oracle-ASR & $0.781{\scriptstyle \pm 0.008}$ & $0.405{\scriptstyle \pm 0.007}$ & $0.840{\scriptstyle \pm 0.001}$ & $0.695{\scriptstyle \pm 0.015}$ & $0.485{\scriptstyle \pm 0.015}$ & $0.641{\scriptstyle \pm 0.004}$ \\
\rowcolor{rowgray}
\quad + Civilian & $0.779{\scriptstyle \pm 0.006}$ & $0.416{\scriptstyle \pm 0.008}$ & $0.843{\scriptstyle \pm 0.010}$ & $0.712{\scriptstyle \pm 0.013}$ & $0.489{\scriptstyle \pm 0.023}$ & $0.648{\scriptstyle \pm 0.006}$ \\
\quad + Speaker Tags & $0.775{\scriptstyle \pm 0.006}$ & $0.385{\scriptstyle \pm 0.013}$ & $0.849{\scriptstyle \pm 0.014}$ & $0.717{\scriptstyle \pm 0.014}$ & $0.506{\scriptstyle \pm 0.010}$ & $0.646{\scriptstyle \pm 0.004}$ \\
\rowcolor{rowgray}
FG/BG-ASR & $0.825{\scriptstyle \pm 0.015}$ & $0.433{\scriptstyle \pm 0.003}$ & $0.865{\scriptstyle \pm 0.001}$ & $0.739{\scriptstyle \pm 0.010}$ & $0.627{\scriptstyle \pm 0.022}$ & $0.698{\scriptstyle \pm 0.002}$ \\
\midrule
\rowcolor{softyellow}
\multicolumn{7}{l}{\textbf{Gemma-4-12B-it}} \\
\rowcolor{rowgray}
Human & $0.737{\scriptstyle \pm 0.013}$ & $0.576{\scriptstyle \pm 0.016}$ & $0.807{\scriptstyle \pm 0.009}$ & $0.761{\scriptstyle \pm 0.019}$ & $0.623{\scriptstyle \pm 0.014}$ & $0.701{\scriptstyle \pm 0.008}$ \\
\quad + Civilian & $0.728{\scriptstyle \pm 0.014}$ & $\mathbf{0.603}{\scriptstyle \pm 0.009}$ & $0.772{\scriptstyle \pm 0.012}$ & $0.731{\scriptstyle \pm 0.008}$ & $\mathbf{0.698}{\scriptstyle \pm 0.015}$ & $\mathbf{0.706}{\scriptstyle \pm 0.010}$ \\
\rowcolor{rowgray}
\quad + Speaker Tags & $0.714{\scriptstyle \pm 0.025}$ & $0.592{\scriptstyle \pm 0.015}$ & $0.797{\scriptstyle \pm 0.002}$ & $0.732{\scriptstyle \pm 0.004}$ & $0.668{\scriptstyle \pm 0.031}$ & $0.700{\scriptstyle \pm 0.009}$ \\
Oracle-ASR & $0.671{\scriptstyle \pm 0.035}$ & $0.551{\scriptstyle \pm 0.026}$ & $0.736{\scriptstyle \pm 0.018}$ & $0.623{\scriptstyle \pm 0.031}$ & $0.556{\scriptstyle \pm 0.012}$ & $0.628{\scriptstyle \pm 0.017}$ \\
\rowcolor{rowgray}
\quad + Civilian & $0.683{\scriptstyle \pm 0.012}$ & $0.544{\scriptstyle \pm 0.027}$ & $0.764{\scriptstyle \pm 0.021}$ & $0.655{\scriptstyle \pm 0.017}$ & $0.579{\scriptstyle \pm 0.026}$ & $0.645{\scriptstyle \pm 0.004}$ \\
\quad + Speaker Tags & $0.673{\scriptstyle \pm 0.020}$ & $0.524{\scriptstyle \pm 0.026}$ & $0.745{\scriptstyle \pm 0.017}$ & $0.647{\scriptstyle \pm 0.028}$ & $0.596{\scriptstyle \pm 0.029}$ & $0.637{\scriptstyle \pm 0.012}$ \\
\rowcolor{rowgray}
FG/BG-ASR & $0.709{\scriptstyle \pm 0.041}$ & $0.600{\scriptstyle \pm 0.013}$ & $0.773{\scriptstyle \pm 0.024}$ & $0.671{\scriptstyle \pm 0.033}$ & $0.616{\scriptstyle \pm 0.050}$ & $0.674{\scriptstyle \pm 0.028}$ \\
\bottomrule
\end{tabular}%
}
\vspace{0.5em}
\end{table*}

\subsubsection{LLM Event Identification - Prompt}
\label{appen_subsec:llm_prompt}
We implement all LLM-based event identification experiments (see section~\ref{subsec:setup_llm} \& ~\ref{subsec:llm_result}) using vLLM~\cite{vllm} for efficient local inference. To support reproducibility and clarify how the event definitions and transcripts are presented to the models, we provide the complete system and user prompts used in our experiments below.

\begin{lstlisting}[
    style=systemprompt,
    caption={System and user prompt for LLM-based traffic-stop event identification.},
    label={lst:judge-system-prompt}
]
SYSTEM_PROMPT = """
You are an expert annotation assistant for police traffic-stop transcripts.

Your task is to determine whether specific officer-action events occurred during a traffic stop, based only on the provided transcript.

Transcript format:
- Each line break "\n" indicates the end of one transcript segment.
- "[officer]" indicates that the segment was spoken by an officer.
- "[civilian]" indicates that the segment was spoken by a civilian.
- If a segment does not include a speaker label, the speaker is unspecified. In that case, infer the likely speaker from the surrounding context when possible.
- "<UNINTELLIGIBLE>" indicates that the speaker said something, but the content cannot be determined.
- The transcript is provided in chronological order.

General decision rules:

1. Use only the transcript content. Do not infer events from common traffic-stop procedures.
2. Predict "Yes" when the transcript contains direct or reasonably clear evidence that the event occurred.
3. Predict "No" only when the transcript does not contain enough evidence that the event occurred.
4. Do not be overly conservative: if the transcript clearly expresses the event using different wording, slang, short commands, or minor ASR errors, predict "Yes".
5. If an event is mentioned only hypothetically, generally, or in an unrelated context, predict "No".
6. "<UNINTELLIGIBLE>" alone is not evidence for any event. However, surrounding intelligible context may still support a "Yes" prediction.
7. If the speaker is not explicitly specified, infer the likely speaker from context when possible. If the event depends on the officer being the speaker and the speaker cannot be reasonably inferred, predict "No".
8. Events can be identified from either officer speech or civilian speech, but the event itself must match the definition below.
9. You must provide a non-empty "evidence_or_reason" field for every event.
10. If the pred is "Yes", "evidence_or_reason" must include a short direct quote or phrase from the transcript that supports the pred.
11. If the pred is "No", "evidence_or_reason" must briefly explain why the transcript does not clearly support the event.
12. Return only valid JSON. Do not include markdown, comments, or extra text.
13. Each pred must be exactly "Yes" or "No".
14. Do not copy placeholder values from the requested output format. Make an independent decision for each event.

Event definitions:

- "step out of vehicle": Predict "Yes" if the officer directs any civilian to exit the vehicle. Examples include commands or requests such as "step out," "get out," "come out," "hop out," "exit the vehicle," or similar wording.
- "handcuffed": Predict "Yes" if any civilian is placed in handcuffs or if the transcript clearly indicates cuffing. Examples include "handcuffs," "cuffs," "cuff you," "put your hands behind your back," "uncuff," or similar wording.
- "parole/probation question": Predict "Yes" if the officer asks about parole or probation status. Examples include "Are you on probation?", "Are you on parole?", "searchable probation?", "PRCS?", or similar wording.
- "weapon inquiry": Predict "Yes" if the officer asks whether the civilian has a weapon. Examples include questions about guns, knives, firearms, weapons, anything sharp, or anything that could hurt the officer.
- "DUI inquiry": Predict "Yes" if the officer asks about alcohol or drug use or possession. Examples include questions about drinking, alcohol, drugs, marijuana, weed, narcotics, being under the influence, possession, or related wording.
"""

USER_PROMPT = """
Analyze the following traffic-stop transcript and determine whether each event occurred.

Return exactly this JSON structure. Replace each <PRED> with "Yes" or "No", and replace each <EVIDENCE_OR_REASON> with a non-empty quote/reason based on the transcript.

{{
  "step out of vehicle": {{
    "pred": "<PRED>",
    "evidence_or_reason": "<EVIDENCE_OR_REASON>"
  }},
  "handcuffed": {{
    "pred": "<PRED>",
    "evidence_or_reason": "<EVIDENCE_OR_REASON>"
  }},
  "parole/probation question": {{
    "pred": "<PRED>",
    "evidence_or_reason": "<EVIDENCE_OR_REASON>"
  }},
  "weapon inquiry": {{
    "pred": "<PRED>",
    "evidence_or_reason": "<EVIDENCE_OR_REASON>"
  }},
  "DUI inquiry": {{
    "pred": "<PRED>",
    "evidence_or_reason": "<EVIDENCE_OR_REASON>"
  }}
}}

Important:
- Do not leave any placeholder text in the final JSON.
- Do not default to "No"; evaluate each event independently.
- Use "Yes" when the transcript contains direct or reasonably clear evidence.
- If pred is "Yes", evidence_or_reason must include a short quote or phrase from the transcript.
- If pred is "No", evidence_or_reason must explain what evidence is missing.

<<<TRANSCRIPT START>>>
{transcript}
<<<TRANSCRIPT END>>>
"""
\end{lstlisting}

\subsubsection{LLM Event Identification -- Civilian Speech and Speaker Tags}
\label{appen_subsec:civilian_spk}
Beyond comparing input conditions with different levels of automation, we further examine whether additional contextual information helps LLMs make more accurate event predictions. In particular, we study the effect of adding civilian speech and segment-level speaker identity. As shown in Table~\ref{appen_tab:llm_result_full}, adding civilian transcripts generally yields modest but consistent improvements across both human-transcript and ASR-based settings. For Qwen3-14B, adding civilian speech improves macro F1 from $0.678$ to $0.704$ under human transcripts, and from $0.641$ to $0.648$ under Oracle-ASR inputs. A similar trend is observed for Gemma-4-12B-it, where macro F1 increases from $0.701$ to $0.706$ in the human-transcript setting, and from $0.628$ to $0.645$ in the Oracle-ASR setting. These results suggest that officer-only transcripts already contain substantial information for identifying traffic-stop events, but civilian responses can provide additional conversational cues that help resolve certain cases, even when the transcripts are automatically generated.

In contrast, adding speaker tags does not consistently improve performance. For example, under the Oracle-ASR setting, Qwen3-14B obtains a macro F1 of $0.648$ with civilian speech, but the score decreases to $0.646$ after adding speaker tags. Gemma-4-12B-it shows a similar pattern, dropping from $0.645$ to $0.637$. One possible explanation is that, for the event categories considered in this work, the LLM primarily relies on the presence of event-related lexical cues rather than explicit speaker identity. Therefore, while speaker tags may improve interpretability and accountability by making the transcript structure clearer to human readers, they do not necessarily provide additional predictive value for the LLM in this setting.

\subsubsection{LLM Event Identification -- Confusion Matrix Analysis}
\label{appen:confusion-matrices}

\begin{figure*}
    \centering
    \includegraphics[width=0.85\textwidth]{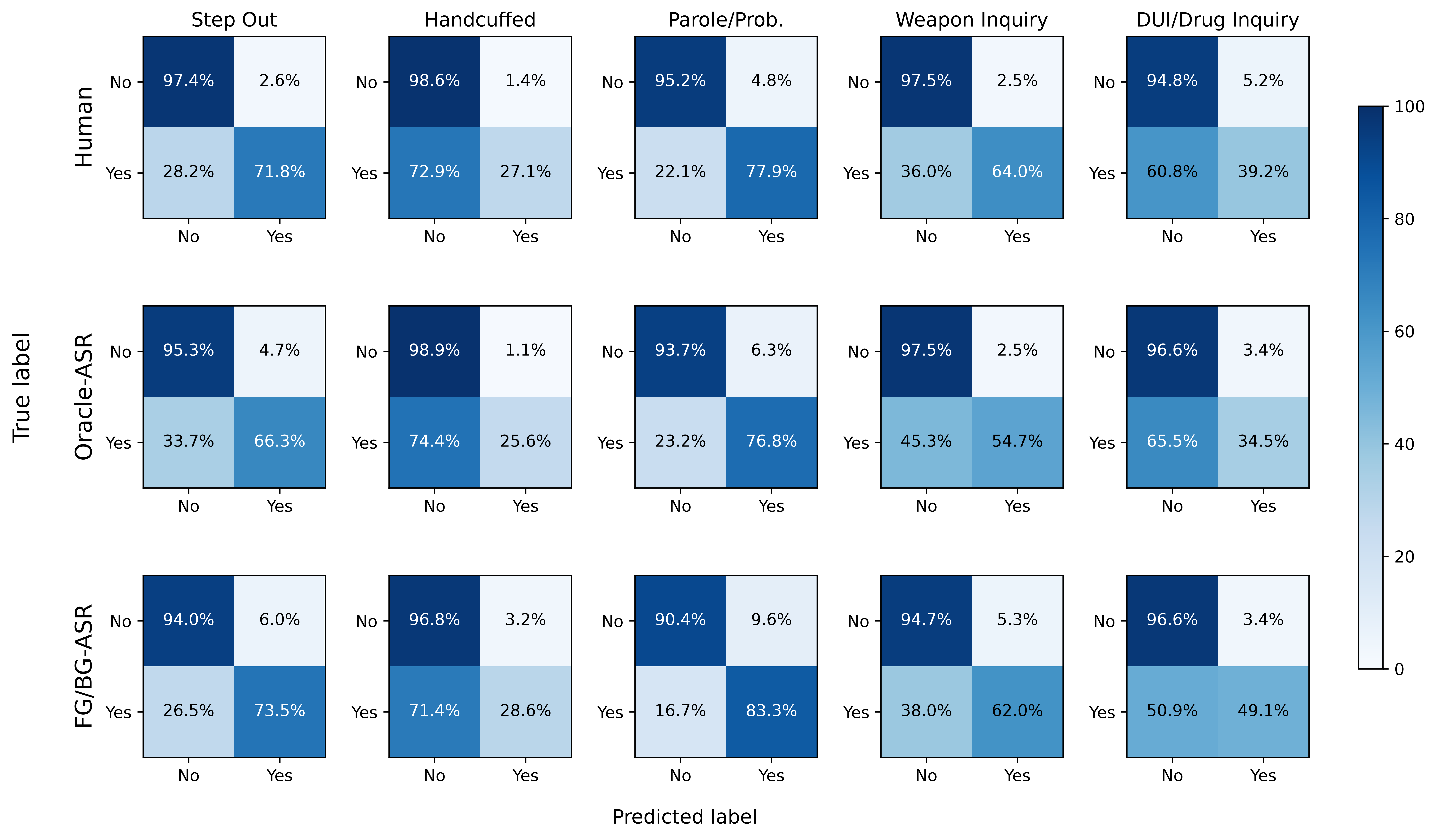}
    \caption{Row-normalized confusion matrices for Qwen3-14B across the five event categories and three input conditions. Rows represent ground-truth labels and columns represent predicted labels. Each ground-truth row sums to 100\%, and values are averaged across three random seeds.}
    \label{fig:qwen-confusion}
\end{figure*}

\begin{figure*}[t]
    \centering
    \includegraphics[width=0.85\textwidth]{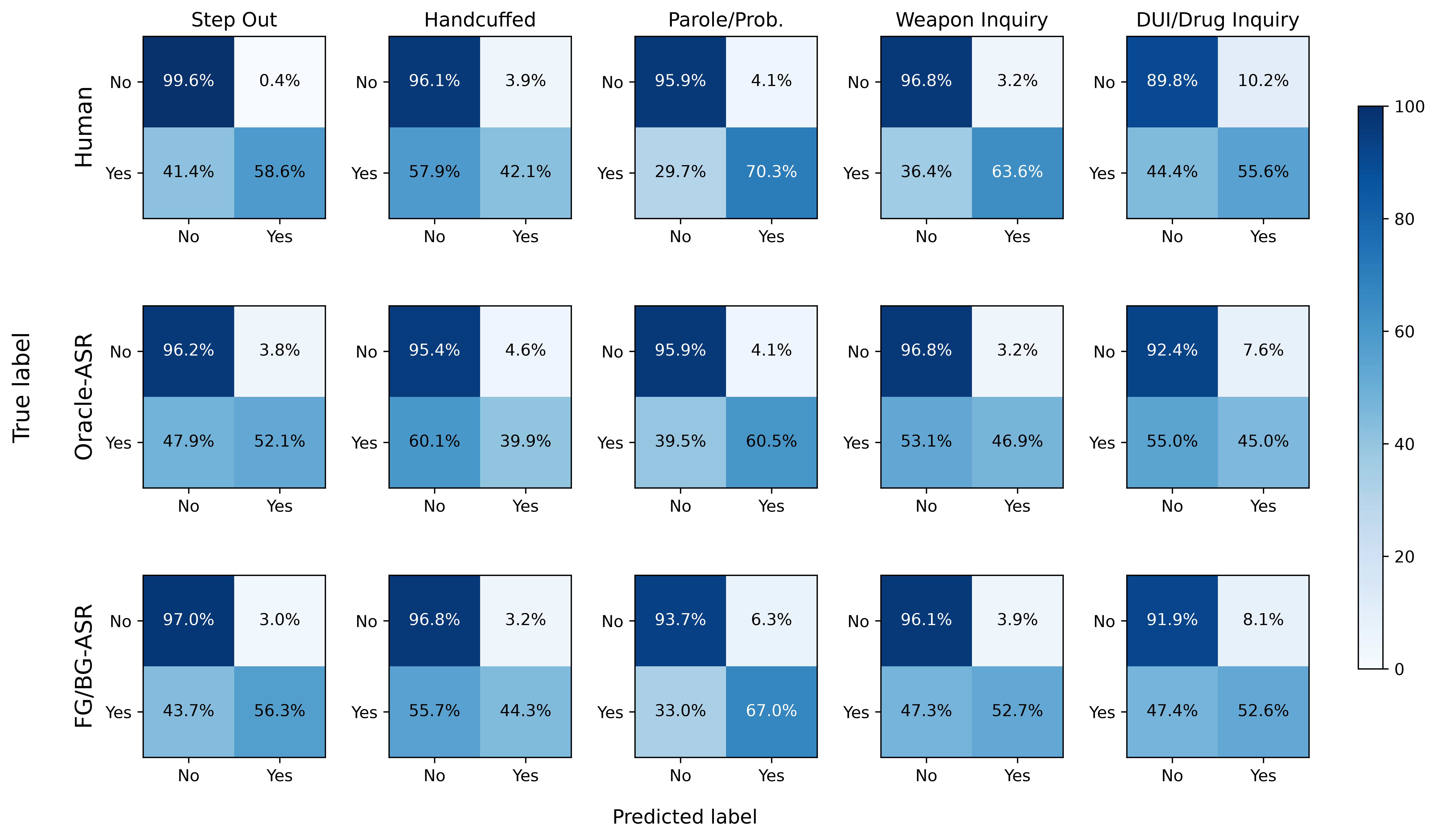}
    \caption{Row-normalized confusion matrices for Gemma-4-12B-it across the five event categories and three input conditions. Rows represent ground-truth labels and columns represent predicted labels. Each ground-truth row sums to 100\%, and values are averaged across three random seeds.}
\label{fig:gemma-confusion}
\end{figure*}

To complement the event-level F1 scores in Table~\ref{tab:llm_result}, Figures~\ref{fig:qwen-confusion} and~\ref{fig:gemma-confusion} in the supplementary material present row-normalized confusion matrices for Qwen3-14B and Gemma-4-12B-it, respectively. Because the five events are not mutually exclusive, each event is treated as an independent binary classification task. The top-left cell of each matrix corresponds to specificity, while the bottom-right cell corresponds to recall for the event-positive class. Values are averaged across three random seeds and normalized within each ground-truth class.

Both models maintain high specificity across event categories and input conditions: specificity ranges from 90.4\% to 98.9\% for Qwen3-14B and from 89.8\% to 99.6\% for Gemma-4-12B-it. Thus, the models do not achieve their positive-class F1 scores by indiscriminately predicting that events occur; an always-positive classifier would instead have zero specificity. Recall varies more substantially across events. Qwen3-14B performs particularly well on Step Out and Parole/Probation, but has low recall for Handcuffed and DUI/Drug Inquiry. Gemma-4-12B-it exhibits a more balanced recall profile, including stronger detection of Handcuffed and DUI/Drug Inquiry under several input conditions, but lower recall than Qwen3-14B for Step Out and Parole/Probation.

For both models, the fully automatic FG/BG-ASR condition improves recall over Oracle-ASR across all five event categories. The largest improvement occurs for Qwen3-14B on DUI/Drug Inquiry, where recall increases from 34.5\% to 49.1\%. These gains are accompanied by modest increases in false-positive rates for some categories, particularly Parole/Probation. Overall, the confusion matrices show that differences across input conditions are driven primarily by changes in event recall rather than a tendency to overpredict positive labels. They also highlight substantial event-specific variation that is not captured by macro-F1 alone.

\end{document}